\documentclass[cameraready]{Interspeech27}
\usepackage{makecell}

\newcommand{\Cc}{\mathcal{C}}

\title{Cross-corpus prediction collapse in speech emotion recognition: a class-average shift, and what it implies for normalisation}

\author[affiliation={1}]{Jie}{Dong}
\author[affiliation={1}, correspondingauthor]{Mahdi}{Zareei}

\address{$^1$School of Engineering and Sciences, Tecnologico de Monterrey, Monterrey, NL, 64700, Mexico}

\email{}

\keywords{speech emotion recognition, cross-corpus evaluation, distribution shift, label shift, normalisation}

\begin{document}
\maketitle
\hypersetup{pdfauthor={Jie Dong, Mahdi Zareei}}

\begin{abstract}
Cross-corpus transfer is central to speech emotion recognition: models trained on a few corpora must handle speech from other recording conditions, speakers and languages. A common failure is that models assign most utterances to one class; we call this collapse. Two accounts exist: either the class priors changed, which label-shift correction addresses, or the feature statistics shifted, which normalisation addresses. We split the target--source feature-mean difference exactly into a class-proportion part and a class-average shift. On 306 source--target pairs from 18 corpora in 8 languages and 22 model configurations, collapse is carried by the class-average shift, not by the class proportions. Correcting the priors does not remove it, while subtracting the mean of unlabelled utterances raises UAR in every configuration and nearly removes collapse with linear heads (+0.054 to +0.097 UAR). Added to source data, the mean shift alone recreates most collapses with linear heads.
\end{abstract}

\section{Introduction}
\label{sec:intro}

Current speech emotion recognition (SER) systems commonly encode speech with a self-supervised encoder and train a downstream classifier on the encoded features~\cite{pepino2021emotion,ma2024emobox}. Their recognition performance drops when they are tested on a corpus other than the one they were trained on~\cite{schuller2010cross}. Self-supervised encoders have not removed this drop: on speech in another language, their accuracy falls markedly, and further than that of human listeners~\cite{han2025crosslingual}. The drop is not spread evenly over the classes. A common failure mode is that most test utterances are assigned to one class, which we call collapse. A neutral-versus-emotional detector trained on IEMOCAP without feature normalisation reached 18.2\% accuracy on uncontrolled recordings that were 87\% neutral, so it labelled most neutral samples emotional~\cite{busso2013ifn}.

Existing studies read such failures in two ways, and each reading comes with its own remedy. Researchers who attribute the failure to wrong priors, that is, to class proportions that differ between the new corpus and the training corpus, re-estimate the target priors from unlabelled data with label-shift methods and re-weight the posteriors~\cite{saerens2002adjusting,alexandari2020bcts}; a cross-corpus SER benchmark likewise adjusts its logits for the class distribution of each test corpus~\cite{osman2024sereval}. These estimates assume that the class-conditional distributions stay fixed, and they lose the conditions for their consistency once those distributions also move~\cite{garg2023rlsbench}. Researchers who treat the problem as a difference in feature statistics usually remove it by normalising per speaker or per corpus~\cite{schuller2010cross,zhang2011unsupervised} or by re-weighting the training utterances for covariate shift~\cite{hassan2013covariate}. Image classification likewise re-estimates normalisation statistics on the target~\cite{li2018adabn,schneider2020covariate}. Normalisation, however, carries its own risk. Estimated over all of a speaker's speech, it can also affect the acoustic differences between emotions, which is why it has been estimated per speaker on neutral speech only~\cite{busso2013ifn}; in image classification, test-time adaptation that updates the model from its own predictions drifts towards dominant classes~\cite{zhao2023delta}. Cross-corpus SER benchmarks and comparisons of test-time adaptation report accuracy or macro-F1, at most broken down by emotion over all pairs~\cite{ma2024emobox,osman2024sereval,dong2026tta}; these do not show how a pair's predictions are distributed over the classes. In SER we found no study that counts collapse across many source--target pairs and model configurations, or asks which reading it follows.

This paper examines the causes of cross-corpus collapse in SER. Following a classical decomposition from demography~\cite{kitagawa1955components}, we first split the feature-mean difference between target and source into the part caused by the class proportions and a class-average shift. Centring the target would remove both parts at once, so its success alone could not tell the two readings apart; the split can. Applied to 306 source--target pairs from 18 corpora and 22 model configurations, this split shows that in every configuration collapse is carried by the class-average shift, not by the class proportions. The cause in turn decides which remedies work. Prior correction, which acts on the class proportions, does not remove collapse, and EM prior estimation even increases it. Subtracting the mean of unlabelled target utterances acts on the mean shift directly: with a few dozen utterances from many speakers, it removes collapse in the reference configuration and raises UAR in every configuration. Finally, the shift alone is enough to recreate most collapses: added to the source's own held-out data, with linear heads, it pushes about two thirds of the collapsing pairs over the threshold and fewer than one in ten of the others.

\section{Setup}
\label{sec:setup}

\nocite{esd,cremad,iemocap,ravdess,savee,jlcorpus,busso2025msppodcast,casia,m3ed,emovo,emozionalmente,subesco,cafe,oreau,caves,thaiser,visec}
\begin{table*}[t]
\centering
\caption{The 18 corpora after mapping to four classes (angry, happy, neutral, sad). Spk.: known speakers; Utt.: utterances (133{,}926 in total). $^{*}$A 42k-utterance subset, of which 9{,}419 utterances have no speaker label. $^{\dagger}$Publicly circulated copy.}
\label{tab:corpora}
\footnotesize
\setlength{\tabcolsep}{3pt}
\begin{tabular}{@{}llrrl@{\hspace{2pt}}c@{\hspace{2pt}}llrrl@{}}
\toprule
Corpus & Language & Spk. & Utt. & Style && Corpus & Language & Spk. & Utt. & Style \\
\cmidrule(r){1-5}\cmidrule(l){7-11}
ESD (Eng.)~\cite{esd} & English (US) & 10 & 14{,}000 & acted && M3ED~\cite{m3ed} & Mandarin & 634 & 21{,}110 & TV drama \\
CREMA-D~\cite{cremad} & English (US) & 91 & 4{,}900 & acted && EMOVO~\cite{emovo} & Italian & 6 & 336 & acted \\
IEMOCAP~\cite{iemocap} & English (US) & 10 & 5{,}531 & \makecell[l]{scripted/improvised,\\dyadic} && Emozionalmente~\cite{emozionalmente} & Italian & 412 & 3{,}944 & acted, crowd \\
RAVDESS~\cite{ravdess} & English (US) & 24 & 384 & acted && SUBESCO~\cite{subesco} & Bengali & 20 & 4{,}000 & acted \\
SAVEE~\cite{savee} & English (Eng.) & 4 & 300 & acted && CaFE~\cite{cafe} & French (CA) & 12 & 504 & acted \\
JL-Corpus~\cite{jlcorpus} & English (NZ) & 4 & 960 & acted && Or\'eau~\cite{oreau} & French (FR) & 32 & 288 & acted \\
MSP-Podcast~\cite{busso2025msppodcast} & English (mixed) & 2{,}017$^{*}$ & 42{,}000 & podcast && CAVES~\cite{caves} & Cantonese & 10 & 1{,}974 & acted \\
ESD (Mand.)~\cite{esd} & Mandarin & 10 & 14{,}000 & acted && THAI SER~\cite{thaiser} & Thai & 160 & 13{,}615 & scripted/improvised \\
CASIA$^{\dagger}$~\cite{casia} & Mandarin & 4 & 800 & acted && ViSEC~\cite{visec} & Vietnamese & 147 & 5{,}280 & film (YouTube) \\
\bottomrule
\end{tabular}
\end{table*}

\subsection{Corpora}
\label{ssec:corpora}

We use the 18 corpora in Table~\ref{tab:corpora}, which cover 8 languages and several elicitation styles. Labels are mapped onto the four classes of EmoBox's cross-corpus benchmark~\cite{ma2024emobox}; IEMOCAP excited is merged into happy, and from RAVDESS only the normal-intensity recordings are used. Each corpus is split once by speaker into a training part and a held-out part. Each source--target pair is a \emph{cell}; there are 306 cross-corpus cells.

\subsection{Model configurations}
\label{ssec:configs}

We test 22 model configurations: four frozen encoders, each combined with five heads, and two models fine-tuned end to end. The encoders are WavLM-Large~\cite{wavlm}, HuBERT-Large~\cite{hubert}, XLS-R~\cite{xlsr} and the Whisper large-v2 encoder~\cite{whisper}\footnote{Hugging Face checkpoints: \url{microsoft/wavlm-large}, \url{facebook/hubert-large-ll60k}, \url{facebook/wav2vec2-xls-r-300m}, \url{openai/whisper-large-v2}, \url{speechbrain/emotion-recognition-wav2vec2-IEMOCAP}, \url{3loi/SER-Odyssey-Baseline-WavLM-Categorical}.}. Every head ends in a linear map, and the decomposition of Section~\ref{sec:method} is taken at its input $h$. For the two linear heads (weighted sum of layers, last layer), $h$ is the head's input; for the MLP (one hidden layer of 256 units), its hidden layer; for a frame-level head with the structure of the EmoBox downstream head~\cite{ma2024emobox}, the pooled input of its last linear layer; for an attentive statistics pooling (ASP) head, the input of its last linear layer. The fine-tuned models are a wav2vec~2.0 model~\cite{baevski2020wav2vec} trained on IEMOCAP~\cite{ravanelli2024speechbrain} and a WavLM model trained on MSP-Podcast~\cite{goncalves2024odyssey}, tested on their 17 other corpora; for them $h$ is the input of their last linear layer. Some quantities were measured only on WavLM with the weighted-layer linear head, which we call the reference configuration. All heads are trained with class-weighted cross-entropy and three seeds, on features standardised with the mean and standard deviation of the source training set. The frame-level and pooling heads hold out 20\% of the training speakers to report validation UAR.

\textbf{Implementation details.} Each corpus's speakers are shuffled with a fixed seed and assigned whole to the held-out part until it holds 30\% of the utterances (50\% for SAVEE and JL-Corpus); no official partition is used. MSP-Podcast enters as a simple random sample of 42{,}000 four-class utterances from its official training split. The held-out part thus holds 30--39\% of the speaker-labelled utterances, and one half in the three corpora with four speakers, whose heads are therefore trained on two speakers. The 9{,}419 MSP-Podcast utterances without a speaker label enter neither part and are scored only when MSP-Podcast is the target. Each encoder receives its input as its feature extractor prescribes: WavLM, HuBERT and XLS-R the waveform normalised to zero mean and unit variance per utterance, Whisper its log-mel input with a 30~s window; the 33 utterances longer than 30~s are truncated. Each head has one fixed set of hyperparameters. Audio is converted to mono by averaging channels and resampled to 16~kHz, with no silence trimming. The linear and MLP heads are trained for 100 epochs with Adam (learning rate $10^{-3}$, linear warm-up over the first 10 epochs, no weight decay) on batches of 256 utterances, with cross-entropy weighted by $N/(Kn_c)$ for a class with $n_c$ of the $N$ training utterances. The frame-level and attentive statistics pooling heads are trained on the last-layer frames for 100 epochs with Adam (learning rate $10^{-4}$, linear warm-up over the first 10 epochs) on batches of 32 utterances with the same class weights. The frame-level head has a hidden size of 256 and no dropout, the pooling head a hidden size of 1{,}024 and dropout 0.5. Every head is used after its last epoch, without early stopping. The seeds are 42, 123 and 456. A cell's class shares are averaged over the three seeds before the collapse threshold is applied; UAR and recalls are computed per seed and averaged.

\subsection{Collapse and metrics}
\label{ssec:metrics}

A cell is \emph{collapsed} when one class receives at least 60\% of the seed-averaged predictions. No target has a class above 47\% of its utterances, so a collapse does not reflect the target's label distribution. We report unweighted average recall (UAR) and the smallest per-class recall (min-R), which exposes a collapse that UAR hides. Intervals are 95\% percentile intervals from a bootstrap that resamples source corpora and target corpora independently with replacement (1{,}000 or 2{,}000 draws per analysis); for the fine-tuned models only targets are resampled.

\section{Methodology}
\label{sec:method}

We decompose the difference between the target and source feature means into a component arising from differences in class proportions and a class-average shift, following a classical decomposition in demography~\cite{kitagawa1955components}, and remove each component from the logits in turn. Let $h_i$ be the input of the head's last linear map for utterance $i$, and $\bar h_S$ and $\bar h_T$ the means of $h$ over the source training set and over the target; the logits and the mean shift are
\begin{equation}
z_i = W h_i + b , \qquad \delta_{st} = \bar h_T - \bar h_S .
\end{equation}
Then the logits decompose exactly as
\begin{equation}
z_i = \underbrace{W\bar h_S + b}_{a_s} + \underbrace{W\delta_{st}}_{c_{st}} + \underbrace{W(h_i - \bar h_T)}_{e_i} ,
\label{eq:decomp}
\end{equation}
where $a_s$ is the source's own constant, $c_{st}$ a per-class constant that the mean shift adds to every target utterance, and $e_i$ a residual that averages to zero over the target. Softmax ignores a constant added to all logits, so constants are compared after centring over classes, written $\Cc(\cdot)$. A change of class priors from $\pi_k$ to $\pi'_k$ adds the constant $\log(\pi'_k/\pi_k)$ to logit $k$~\cite{saerens2002adjusting}, which has the same form as $c_{st}$, so on its own the constant cannot tell the two accounts apart. Let $\pi_S(c)$, $\pi_T(c)$ be the class proportions and $m_S(c)$, $m_T(c)$ the class means of $h$ in the source and the target, and
\begin{equation}
d_c = m_T(c) - m_S(c), \qquad \bar d = \frac{1}{K}\sum_{c} d_c ,
\end{equation}
with $K=4$ classes. The mean shift then splits exactly into three components,
\begin{equation}
\delta_{st} = P + D + I ,
\end{equation}
the class-proportion component $P$, the class-average component $D$ and the remainder $I$:
\begin{align}
P &= \sum_c \bigl(\pi_T(c)-\pi_S(c)\bigr)\, m_S(c) , \\
D &= \bar d , \\
I &= \sum_c \pi_T(c)\,\bigl(d_c-\bar d\bigr) .
\end{align}
A second ordering uses $m_T$ in $P$ and $\pi_S$ in $I$. The share of a component is the squared norm of its centred contribution $\Cc(W\cdot)$ over the sum for $P$, $D$ and $I$, computed per seed and averaged. $P$ corresponds to target shift and $D$ to the class-average location shift within conditional shift~\cite{zhang2013target}; normalising per corpus~\cite{schuller2010cross,zhang2011unsupervised} removes the whole mean shift, $P$ included. \textbf{CF-D} and \textbf{CF-P} remove one component from the logits:
\begin{equation}
z_i^{\mathrm{CF\text{-}D}} = z_i - WD , \qquad z_i^{\mathrm{CF\text{-}P}} = z_i - WP .
\end{equation}
They use target labels and serve only as analysis.

As a positive control, in the reference configuration we resample each target so that one class makes up 50\%, 60\% or 70\% of its utterances (5 draws per cell and majority class), and record the share of $P$.

\section{Results}
\label{sec:results}

\subsection{Collapse is carried by the class-average shift: prior correction fails, mean subtraction works}
\label{ssec:establish}

We first checked whether collapse is confined to one kind of head. It is not: every configuration collapses (Table~\ref{tab:main}), and every frozen-encoder configuration still collapses at thresholds of 0.5 and 0.7. The attentive statistics pooling (ASP) head collapses least, but it also fits its own corpus less well and varies more between seeds than the frame-level head, so fewer collapsed cells need not mean a more robust head. Collapse is therefore a property of cross-corpus transfer rather than a defect of one classifier.

\begin{table}[t]
\centering
\caption{Collapse and its cause, one row per configuration. Collapsed: cells in which one class receives at least 60\% of the predictions (of 306 cells; fine-tuned models: of 17). After $-D$, after $-P$: collapsed cells that stay collapsed when $D$ or $P$ is removed from the logits ($P$: orderings 1/2). Class from $D$, from $P$: collapsed cells whose collapse class is the top class of $\Cc(a_s+WD)$ or $\Cc(a_s+WP)$. $D$ share: median over all cells of the share of $D$ in the constant, averaged over the two orderings. The fine-tuned rows' after-$-P$ column and the class-from-$P$ column use ordering 1. Linear: weighted-layer linear head; last lin.: linear head on the last layer; frame: frame-level head; ASP: attentive statistics pooling head.}
\label{tab:main}
\footnotesize
\setlength{\tabcolsep}{1.6pt}
\begin{tabular}{llcccccc}
\toprule
 & & & \multicolumn{2}{c}{still collapsed} & \multicolumn{2}{c}{class from} & \\
\cmidrule(lr){4-5}\cmidrule(lr){6-7}
Encoder & Head & \makecell{Col-\\lapsed} & \makecell{after\\$-D$} & \makecell{after\\$-P$} & $D$ & $P$ & \makecell{$D$\\share} \\
\midrule
\multicolumn{8}{l}{\emph{Frozen encoders}} \\
WavLM & linear & 64 & 0 & 59/61 & 64 & 6 & 0.975 \\
 & last lin. & 86 & 0 & 75/81 & 86 & 16 & 0.981 \\
 & MLP & 77 & 0 & 70/73 & 77 & 19 & 0.960 \\
 & frame & 75 & 0 & 66/69 & 75 & 21 & 0.965 \\
 & ASP & 31 & 0 & 28/31 & 31 & 7 & 0.941 \\
HuBERT & linear & 103 & 0 & 89/95 & 103 & 32 & 0.980 \\
 & last lin. & 86 & 0 & 78/83 & 86 & 26 & 0.988 \\
 & MLP & 83 & 0 & 74/80 & 83 & 23 & 0.967 \\
 & frame & 81 & 0 & 75/78 & 81 & 32 & 0.979 \\
 & ASP & 35 & 0 & 34/35 & 34 & 7 & 0.970 \\
XLS-R & linear & 88 & 0 & 80/83 & 88 & 9 & 0.982 \\
 & last lin. & 100 & 0 & 94/97 & 100 & 25 & 0.983 \\
 & MLP & 68 & 0 & 57/65 & 68 & 11 & 0.968 \\
 & frame & 109 & 0 & 103/107 & 109 & 16 & 0.991 \\
 & ASP & 23 & 0 & 21/23 & 22 & 1 & 0.960 \\
Whisper & linear & 89 & 0 & 85/87 & 89 & 18 & 0.984 \\
 & last lin. & 81 & 0 & 74/77 & 81 & 15 & 0.974 \\
 & MLP & 89 & 0 & 83/83 & 89 & 27 & 0.966 \\
 & frame & 60 & 2 & 52/58 & 59 & 11 & 0.954 \\
 & ASP & 12 & 0 & 8/11 & 12 & 3 & 0.911 \\
\midrule
\multicolumn{8}{l}{\emph{Fine-tuned end to end}} \\
wav2vec2 & -- & 3 & 0 & 3 & 3 & 1 & 0.963 \\
WavLM & -- & 2 & 0 & 2 & 2 & 2 & 0.924 \\
\bottomrule
\end{tabular}
\end{table}

Removing the class-average shift $D$ from the logits leaves almost no cell collapsed; removing the class proportions $P$ leaves most collapsed cells collapsed (Table~\ref{tab:main}). $D$ also points to the right class: the top class of $\Cc(a_s+WD)$ is the collapse class in almost every collapsed cell, whereas with the linear heads of the four encoders the source head's own preference $\Cc(a_s)$ is the collapse class in only a minority of them. The reason is that $D$ moves the features of every class the same way, and the last linear map of the head turns this common move into one constant added to the logits of every target utterance, so all of them lean towards the same class. The dominance of $D$ is a property of the data, not of the decomposition. The decomposition is linear in the class means of $h$, so a change of class priors enters $P$ whatever the head. When such a change is injected in the reference configuration, the median share of $P$ in the constant rises from 0.016 at the original proportions to 0.320 when one class makes up 70\% of the target. The collapse we observe is thus a shift of the whole corpus, not a change in how often each emotion occurs.

\begin{table}[t]
\centering
\caption{Remedies in the reference configuration. Collapsed: cells collapsed after the remedy (of 306). UAR over all 306 cells; UAR and smallest per-class recall (min-R) over the 64 cells that collapse without a remedy. CORAL, cov.\ only: its covariance step alone. $\dagger$: uses target labels or the whole target corpus, so it serves as a reference, not as a deployable remedy. The pool mean is scored on the last 30\% of five random orders of each target, the other rows on all target utterances. Results for the other configurations are given in the text.}
\label{tab:remedy}
\footnotesize
\setlength{\tabcolsep}{4pt}
\begin{tabular}{lcccc}
\toprule
 & & all cells & \multicolumn{2}{c}{64 collapsed cells} \\
\cmidrule(lr){3-3}\cmidrule(lr){4-5}
Remedy & Collapsed & UAR & UAR & min-R \\
\midrule
no remedy (C0) & 64 & 0.503 & 0.402 & 0.081 \\
\midrule
\multicolumn{5}{l}{\emph{Acting on the class priors}} \\
true target priors$^\dagger$ & 65 & 0.501 & 0.399 & 0.082 \\
EM prior estimate & 150 & 0.429 & 0.307 & 0.010 \\
\midrule
\multicolumn{5}{l}{\emph{Acting on the feature statistics}} \\
pool mean, $N{=}64$ & 0 & 0.581 & 0.568 & 0.398 \\
target z-norm$^\dagger$ & 0 & 0.588 & 0.573 & 0.419 \\
target mean$^\dagger$ & 0 & 0.586 & 0.573 & 0.421 \\
CORAL, cov.\ only$^\dagger$ & 121 & 0.458 & 0.410 & 0.088 \\
\quad + target mean$^\dagger$ & 0 & 0.590 & 0.581 & 0.457 \\
\bottomrule
\end{tabular}
\vspace{-8pt}
\end{table}

Because the cause is a shift rather than a change of priors, the remedies of the label-shift account fail (Table~\ref{tab:remedy}). The heads are trained with class-weighted cross-entropy, so their training prior is uniform. Re-weighting their posteriors with the true target priors leaves almost every collapsed cell collapsed: the target priors are close to uniform, so re-weighting by them adds almost no constant, whereas the constant behind collapse comes from $D$, which the class proportions do not set. The EM estimate of Saerens et al.~\cite{saerens2002adjusting} makes collapse worse, with or without calibration by BCTS~\cite{alexandari2020bcts}: a collapsed cell's posteriors already favour one class, so EM assigns that class a high prior and reinforces the collapse. Both results hold in all twenty frozen-encoder configurations.

\begin{figure}[t]
\centering
\includegraphics[width=0.9\columnwidth]{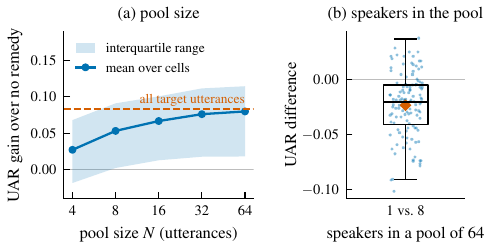}
\caption{Mean subtraction in the reference configuration (5 random draws per cell; in panel (b), 2 for the one-speaker pool in 17 cells). (a) UAR gain over no remedy (C0) when the pool is the first $N$ utterances of a random arrival order (306 cells); line: mean over cells; band: interquartile range over cells; dashed line: mean of all target utterances. (b) Pool of 64 utterances: per-cell UAR difference, pool from one speaker minus pool from eight speakers (119 cells from 7 targets on which both pools fit); whiskers at 1.5 interquartile ranges, diamond: mean.}
\label{fig:pop}
\end{figure}

Mean subtraction works. Subtracting a mean of unlabelled target logits,
\begin{equation}
z_i' = z_i - \bigl(\bar z_{\mathrm{pool}} - a_s\bigr) ,
\end{equation}
equals moving the pool's mean of $h$ onto the source mean $\bar h_S$ before the last linear map. It works because the pool mean contains the constant itself, which comes almost entirely from $D$ (Table~\ref{tab:main}). With a pool of 64 utterances it removes collapse in the reference configuration and raises UAR by 0.080 (CI 0.055--0.109, against no remedy on the same utterances; Fig.~\ref{fig:pop}a). With the linear heads of all four encoders, the gain at 64 utterances nearly reaches that of the whole target mean. With these eight linear heads only one cell collapses, in one draw, and UAR rises by 0.054 to 0.097. It raises UAR in every other configuration too, including the two fine-tuned models, with all intervals above zero, and in every frozen-encoder configuration it leaves almost no cell collapsed. More target information adds little: z-normalising with the same pool barely improves on the pool mean in any frozen-encoder configuration. CORAL~\cite{sun2016coral}, applied as its covariance step alone (recolouring the source training features to the target covariance and retraining the head, so $D$ stays in place), makes collapse worse in all twelve configurations where it was tested. Once the target mean is also moved, it changes UAR little, and with the weighted-layer linear heads it raises the smallest per-class recall over all cells. What corrects collapse is the mean, not the variance or covariance.

The mean has to come from the target itself and from many speakers. The average shift of the other targets, which uses no target data, releases only part of the collapsed cells in every frozen-encoder configuration and newly collapses others. A pool from one speaker gains less than a pool from eight speakers on the same cells, with the linear heads of all four encoders (Fig.~\ref{fig:pop}b), probably because a one-speaker mean also carries that speaker's own voice and emotion mix, which the target mean averages out. When one class truly dominates the target, the mean removes the class proportions as well. With targets resampled, where possible, so that one class makes up 70\%, mean subtraction in the reference configuration still prevents collapse onto the other classes and raises UAR, but lowers weighted accuracy by 0.057; weighted accuracy falls in every configuration, with intervals below zero in all but the fine-tuned wav2vec~2.0 model and the XLS-R frame-level head. This is the price of mean subtraction when the imbalance is real.

\subsection{With linear heads, the mean shift alone recreates most collapses}
\label{ssec:further}

If collapse comes from the shift between corpora, the shift alone should reproduce it. With both linear heads of the four encoders (weighted-layer and last-layer), we transplant the constant computed from the unlabelled target mean into the logits of the source's own held-out set, which never collapses. It pushes about two thirds of the collapsed cells over the threshold, against fewer than one in ten of the cells that do not collapse. That it also reproduces the collapse class follows largely from Eq.~(\ref{eq:decomp}), since the target's mean logit is $a_s+c_{st}$. The residuals are usually less spread out on the target than on the source; with $\kappa_{st}$ the ratio of the root-mean-square norm of $\Cc(z_i-a_s-c_{st})$ on the target to that on the source, rescaling the target residuals to the source's spread,
\begin{equation}
z_i' = \bar z_T + \frac{z_i-\bar z_T}{\kappa_{st}} ,
\end{equation}
releases more collapsed cells than it newly collapses with every linear head. Crossing also goes with the head: in collapsed cells the head's relative gain along $D$ is larger than in the other cells, although it does not single $D$ out among the directions of the source features. The shift thus decides which class wins; whether it wins by enough to cross the threshold depends on the spread and goes with how strongly the head amplifies $D$.

\section{Conclusion}
\label{sec:discussion}

We split the feature-mean shift between SER corpora into a class-proportion part and a class-average shift to find why models collapse onto one class. Across encoders, heads and fine-tuned models, the split points to one cause: the target corpus as a whole moves in feature space, and the classifier turns this common move into a preference for one class. The collapse we observe is therefore not a label-shift problem. Correcting the class priors does not help, whereas subtracting the target mean, estimated from unlabelled speech of many speakers, repairs much of it. With linear heads, the shift alone recreates most collapses; whether a pair crosses the threshold also depends on how spread out the target utterances are. More broadly, cross-corpus evaluations of SER should report how the predictions are distributed over the classes, since averages such as UAR hide collapse. The shift itself mixes recording channel, speaker population, language and annotation practice; separating them is our next step.

\ifcameraready
\section{Acknowledgements}
We thank Microsoft AI for Good for providing the Azure cloud computing resources used in this work.
\fi

\bibliographystyle{IEEEtran}
\bibliography{refs}

\begin{thebibliography}{10}
\providecommand{\url}[1]{#1}
\csname url@samestyle\endcsname
\providecommand{\newblock}{\relax}
\providecommand{\bibinfo}[2]{#2}
\providecommand{\BIBentrySTDinterwordspacing}{\spaceskip=0pt\relax}
\providecommand{\BIBentryALTinterwordstretchfactor}{4}
\providecommand{\BIBentryALTinterwordspacing}{\spaceskip=\fontdimen2\font plus
\BIBentryALTinterwordstretchfactor\fontdimen3\font minus
  \fontdimen4\font\relax}
\providecommand{\BIBforeignlanguage}[2]{{%
\expandafter\ifx\csname l@#1\endcsname\relax
\typeout{** WARNING: IEEEtran.bst: No hyphenation pattern has been}%
\typeout{** loaded for the language `#1'. Using the pattern for}%
\typeout{** the default language instead.}%
\else
\language=\csname l@#1\endcsname
\fi
#2}}
\providecommand{\BIBdecl}{\relax}
\BIBdecl

\bibitem{pepino2021emotion}
L.~Pepino, P.~Riera, and L.~Ferrer, ``Emotion recognition from speech using
  wav2vec 2.0 embeddings,'' in \emph{Proc. Interspeech}, 2021, pp. 3400--3404.

\bibitem{ma2024emobox}
Z.~Ma, M.~Chen, H.~Zhang, Z.~Zheng, W.~Chen, X.~Li, J.~Ye, X.~Chen, and
  T.~Hain, ``{EmoBox}: Multilingual multi-corpus speech emotion recognition
  toolkit and benchmark,'' in \emph{Proc. Interspeech}, 2024, pp. 1580--1584.

\bibitem{schuller2010cross}
B.~Schuller, B.~Vlasenko, F.~Eyben, M.~W{\"o}llmer, A.~Stuhlsatz, A.~Wendemuth,
  and G.~Rigoll, ``Cross-corpus acoustic emotion recognition: Variances and
  strategies,'' \emph{IEEE Trans. Affect. Comput.}, vol.~1, no.~2, pp.
  119--131, 2010.

\bibitem{han2025crosslingual}
Z.~Han, T.~Geng, H.~Feng, J.~Yuan, K.~Richmond, and Y.~Li, ``Cross-lingual
  speech emotion recognition: Humans vs. self-supervised models,'' in
  \emph{Proc. IEEE ICASSP}, 2025, pp. 1--5.

\bibitem{busso2013ifn}
C.~Busso, S.~Mariooryad, A.~Metallinou, and S.~Narayanan, ``Iterative feature
  normalization scheme for automatic emotion detection from speech,''
  \emph{IEEE Trans. Affect. Comput.}, vol.~4, no.~4, pp. 386--397, 2013.

\bibitem{saerens2002adjusting}
M.~Saerens, P.~Latinne, and C.~Decaestecker, ``Adjusting the outputs of a
  classifier to new a priori probabilities: A simple procedure,'' \emph{Neural
  Comput.}, vol.~14, no.~1, pp. 21--41, 2002.

\bibitem{alexandari2020bcts}
A.~Alexandari, A.~Kundaje, and A.~Shrikumar, ``Maximum likelihood with
  bias-corrected calibration is hard-to-beat at label shift adaptation,'' in
  \emph{Proc. ICML}, ser. PMLR, vol. 119, 2020, pp. 222--232.

\bibitem{osman2024sereval}
M.~Osman, D.~Z. Kaplan, and T.~Nadeem, ``{SER} evals: In-domain and
  out-of-domain benchmarking for speech emotion recognition,'' in \emph{Proc.
  Interspeech}, 2024, pp. 1395--1399.

\bibitem{garg2023rlsbench}
S.~Garg, N.~Erickson, J.~Sharpnack, A.~Smola, S.~Balakrishnan, and Z.~C.
  Lipton, ``{RLSbench}: Domain adaptation under relaxed label shift,'' in
  \emph{Proc. ICML}, ser. PMLR, vol. 202, 2023, pp. 10\,879--10\,928.

\bibitem{zhang2011unsupervised}
Z.~Zhang, F.~Weninger, M.~W{\"o}llmer, and B.~Schuller, ``Unsupervised learning
  in cross-corpus acoustic emotion recognition,'' in \emph{Proc. IEEE ASRU},
  2011, pp. 523--528.

\bibitem{hassan2013covariate}
A.~Hassan, R.~Damper, and M.~Niranjan, ``On acoustic emotion recognition:
  Compensating for covariate shift,'' \emph{IEEE Trans. Audio, Speech, Lang.
  Process.}, vol.~21, no.~7, pp. 1458--1468, 2013.

\bibitem{li2018adabn}
Y.~Li, N.~Wang, J.~Shi, X.~Hou, and J.~Liu, ``Adaptive batch normalization for
  practical domain adaptation,'' \emph{Pattern Recognit.}, vol.~80, pp.
  109--117, 2018.

\bibitem{schneider2020covariate}
S.~Schneider, E.~Rusak, L.~Eck, O.~Bringmann, W.~Brendel, and M.~Bethge,
  ``Improving robustness against common corruptions by covariate shift
  adaptation,'' in \emph{Proc. NeurIPS}, vol.~33, 2020, pp. 11\,539--11\,551.

\bibitem{zhao2023delta}
B.~Zhao, C.~Chen, and S.-T. Xia, ``{DELTA}: Degradation-free fully test-time
  adaptation,'' in \emph{Proc. ICLR}, 2023.

\bibitem{dong2026tta}
J.~Dong, H.~Jia, and T.~Dang, ``Test time adaptation for speech emotion
  recognition,'' in \emph{Proc. IEEE ICASSP}, 2026, pp. 17\,157--17\,161.

\bibitem{kitagawa1955components}
E.~M. Kitagawa, ``Components of a difference between two rates,'' \emph{J.
  Amer. Statist. Assoc.}, vol.~50, no. 272, pp. 1168--1194, 1955.

\bibitem{esd}
K.~Zhou, B.~Sisman, R.~Liu, and H.~Li, ``Emotional voice conversion: Theory,
  databases and {ESD},'' \emph{Speech Commun.}, vol. 137, pp. 1--18, 2022.

\bibitem{cremad}
H.~Cao, D.~G. Cooper, M.~K. Keutmann, R.~C. Gur, A.~Nenkova, and R.~Verma,
  ``{CREMA-D}: Crowd-sourced emotional multimodal actors dataset,'' \emph{IEEE
  Trans. Affect. Comput.}, vol.~5, no.~4, pp. 377--390, 2014.

\bibitem{iemocap}
C.~Busso, M.~Bulut, C.-C. Lee, A.~Kazemzadeh, E.~Mower, S.~Kim, J.~N. Chang,
  S.~Lee, and S.~S. Narayanan, ``{IEMOCAP}: interactive emotional dyadic motion
  capture database,'' \emph{Lang. Resour. Eval.}, vol.~42, no.~4, pp. 335--359,
  2008.

\bibitem{ravdess}
S.~R. Livingstone and F.~A. Russo, ``The {Ryerson} audio-visual database of
  emotional speech and song ({RAVDESS}): A dynamic, multimodal set of facial
  and vocal expressions in {North American English},'' \emph{PLOS ONE},
  vol.~13, no.~5, p. e0196391, 2018.

\bibitem{savee}
S.~Haq and P.~J.~B. Jackson, ``Multimodal emotion recognition,'' in
  \emph{Machine Audition: Principles, Algorithms and Systems}.\hskip 1em plus
  0.5em minus 0.4em\relax IGI Global, 2011, pp. 398--423.

\bibitem{jlcorpus}
J.~James, L.~Tian, and C.~I. Watson, ``An open source emotional speech corpus
  for human robot interaction applications,'' in \emph{Proc. Interspeech},
  2018, pp. 2768--2772.

\bibitem{busso2025msppodcast}
C.~Busso, R.~Lotfian, K.~Sridhar, A.~N. Salman, W.-C. Lin, L.~Goncalves,
  S.~Parthasarathy, A.~R. Naini, S.-G. Leem, L.~Martinez-Lucas, H.-C. Chou, and
  P.~Mote, ``The {MSP-Podcast} corpus,'' \emph{IEEE Trans. Affect. Comput.},
  vol.~17, no.~3, pp. 3065--3083, 2026, arXiv:2509.09791.

\bibitem{casia}
J.~Tao, F.~Liu, M.~Zhang, and H.~Jia, ``Design of speech corpus for {Mandarin}
  text to speech,'' in \emph{Proc. Blizzard Challenge 2008 Workshop}, 2008.

\bibitem{m3ed}
J.~Zhao, T.~Zhang, J.~Hu, Y.~Liu, Q.~Jin, X.~Wang, and H.~Li, ``{M3ED}:
  Multi-modal multi-scene multi-label emotional dialogue database,'' in
  \emph{Proc. ACL}, 2022, pp. 5699--5710.

\bibitem{emovo}
G.~Costantini, I.~Iaderola, A.~Paoloni, and M.~Todisco, ``{EMOVO} corpus: an
  {Italian} emotional speech database,'' in \emph{Proc. LREC}, 2014, pp.
  3501--3504.

\bibitem{emozionalmente}
F.~Catania, J.~W. Wilke, and F.~Garzotto, ``Emozionalmente: A crowdsourced
  corpus of simulated emotional speech in {Italian},'' \emph{IEEE Trans. Audio,
  Speech, Lang. Process.}, vol.~33, pp. 1142--1155, 2025.

\bibitem{subesco}
S.~Sultana, M.~S. Rahman, M.~R. Selim, and M.~Z. Iqbal, ``{SUST Bangla
  Emotional Speech Corpus (SUBESCO)}: An audio-only emotional speech corpus for
  {Bangla},'' \emph{PLOS ONE}, vol.~16, no.~4, p. e0250173, 2021.

\bibitem{cafe}
P.~Gournay, O.~Lahaie, and R.~Lefebvre, ``A {Canadian French} emotional speech
  dataset,'' in \emph{Proc. ACM MMSys}, 2018, pp. 399--402.

\bibitem{oreau}
\BIBentryALTinterwordspacing
L.~Kerkeni, C.~Cleder, Y.~Serrestou, and K.~Raoof, ``French emotional speech
  database -- {Or{\'e}au},'' Zenodo dataset, version 1, 2020. [Online].
  Available: \url{https://doi.org/10.5281/zenodo.4405783}
\BIBentrySTDinterwordspacing

\bibitem{caves}
C.~S. Chong, C.~Davis, and J.~Kim, ``A {Cantonese} audio-visual emotional
  speech ({CAVES}) dataset,'' \emph{Behav. Res. Methods}, vol.~56, no.~5, pp.
  5264--5278, 2024.

\bibitem{thaiser}
J.~Wongpithayadisai, C.~Chaksangchaichot, S.~Sangnark, P.~Prakrankamanant,
  K.~Gangwanpongpun, S.~Boonpunmongkol, P.~Milindasuta, D.~Na-Pombejra,
  S.~Nutanong, and E.~Chuangsuwanich, ``{Thai} speech emotion recognition
  ({THAI-SER}) corpus,'' \emph{Lang. Resour. Eval.}, vol.~60, no.~3, p.~59,
  2026.

\bibitem{visec}
P.~V. Thanh, N.~T.~T. Huyen, P.~N. Quan, and N.~T.~T. Trang, ``A robust
  pitch-fusion model for speech emotion recognition in tonal languages,'' in
  \emph{Proc. IEEE ICASSP}, 2024, pp. 12\,386--12\,390.

\bibitem{wavlm}
S.~Chen, C.~Wang, Z.~Chen, Y.~Wu, S.~Liu, Z.~Chen, J.~Li, N.~Kanda,
  T.~Yoshioka, X.~Xiao, J.~Wu, L.~Zhou, S.~Ren, Y.~Qian, Y.~Qian, J.~Wu,
  M.~Zeng, X.~Yu, and F.~Wei, ``{WavLM}: Large-scale self-supervised
  pre-training for full stack speech processing,'' \emph{IEEE J. Sel. Topics
  Signal Process.}, vol.~16, no.~6, pp. 1505--1518, 2022.

\bibitem{hubert}
W.-N. Hsu, B.~Bolte, Y.-H.~H. Tsai, K.~Lakhotia, R.~Salakhutdinov, and
  A.~Mohamed, ``{HuBERT}: Self-supervised speech representation learning by
  masked prediction of hidden units,'' \emph{IEEE/ACM Trans. Audio, Speech,
  Lang. Process.}, vol.~29, pp. 3451--3460, 2021.

\bibitem{xlsr}
A.~Babu, C.~Wang, A.~Tjandra, K.~Lakhotia, Q.~Xu, N.~Goyal, K.~Singh, P.~von
  Platen, Y.~Saraf, J.~Pino, A.~Baevski, A.~Conneau, and M.~Auli, ``{XLS-R}:
  Self-supervised cross-lingual speech representation learning at scale,'' in
  \emph{Proc. Interspeech}, 2022, pp. 2278--2282.

\bibitem{whisper}
A.~Radford, J.~W. Kim, T.~Xu, G.~Brockman, C.~McLeavey, and I.~Sutskever,
  ``Robust speech recognition via large-scale weak supervision,'' in
  \emph{Proc. ICML}, ser. PMLR, vol. 202, 2023, pp. 28\,492--28\,518.

\bibitem{baevski2020wav2vec}
A.~Baevski, Y.~Zhou, A.~Mohamed, and M.~Auli, ``wav2vec 2.0: A framework for
  self-supervised learning of speech representations,'' in \emph{Proc.
  NeurIPS}, vol.~33, 2020, pp. 12\,449--12\,460.

\bibitem{ravanelli2024speechbrain}
M.~Ravanelli, T.~Parcollet, A.~Moumen, S.~de~Langen, C.~Subakan, P.~Plantinga,
  Y.~Wang, P.~Mousavi, L.~{Della Libera}, A.~Ploujnikov, F.~Paissan, D.~Borra,
  S.~Zaiem, Z.~Zhao, S.~Zhang, G.~Karakasidis, S.-L. Yeh, P.~Champion,
  A.~Rouhe, R.~Braun, F.~Mai, J.~Zuluaga-Gomez, S.~M. Mousavi, A.~Nautsch,
  H.~Nguyen, X.~Liu, S.~Sagar, J.~Duret, S.~Mdhaffar, G.~Laperri{\`e}re,
  M.~Rouvier, R.~{De Mori}, and Y.~Est{\`e}ve, ``Open-source conversational
  {AI} with {SpeechBrain} 1.0,'' \emph{J. Mach. Learn. Res.}, vol.~25, no. 333,
  pp. 1--11, 2024.

\bibitem{goncalves2024odyssey}
L.~Goncalves, A.~N. Salman, A.~R. Naini, L.~Moro-Vel{\'a}zquez, T.~Thebaud,
  P.~Garcia, N.~Dehak, B.~Sisman, and C.~Busso, ``Odyssey 2024 -- speech
  emotion recognition challenge: Dataset, baseline framework, and results,'' in
  \emph{Proc. Odyssey}, 2024, pp. 247--254.

\bibitem{zhang2013target}
K.~Zhang, B.~Sch{\"o}lkopf, K.~Muandet, and Z.~Wang, ``Domain adaptation under
  target and conditional shift,'' in \emph{Proc. ICML}, ser. PMLR, vol.~28,
  no.~3, 2013, pp. 819--827.

\bibitem{sun2016coral}
B.~Sun, J.~Feng, and K.~Saenko, ``Return of frustratingly easy domain
  adaptation,'' in \emph{Proc. AAAI}, vol.~30, no.~1, 2016.

\end{thebibliography}

\end{document}